\documentclass[12pt]{article}
\usepackage{amsmath}
\usepackage{graphicx}
\usepackage{natbib}
\usepackage{url}
\usepackage{mathtools}
\usepackage{amsfonts}
\usepackage{amssymb}
\usepackage{booktabs}
\usepackage[tableposition=top]{caption}
\usepackage{bm}
\usepackage[nodisplayskipstretch]{setspace}
\usepackage{float}
\usepackage{placeins}
\usepackage{color}
\usepackage[colorlinks=true,linkcolor=blue,citecolor=black]{hyperref}

\usepackage{amsthm}
\theoremstyle{plain}
\newtheorem{theorem}{Theorem}

\newtheorem{proposition}{Proposition}
\newtheorem{corollary}{Corollary}
\theoremstyle{definition}

\newtheorem{assumption}{Assumption}

\newcommand{\blind}{1}

\allowdisplaybreaks

\newcommand{\ba}{\bm a}
\newcommand{\bA}{\mathbf{A}}
\newcommand{\bH}{\mathbf{H}}
\newcommand{\E}{\mathbb{E}}
\newcommand{\pr}{\mathbb{P}}
\newcommand{\rmax}{\overline{r}}
\newcommand{\norm}[1]{\left\|#1\right\|}
\newcommand{\hd}[2]{\begin{tabular}[b]{@{}c@{}}#1\\#2\end{tabular}}
\numberwithin{equation}{section}

\begin{document}

\def\spacingset#1{\renewcommand{\baselinestretch}%
{#1}\small\normalsize} \spacingset{1}


\if1\blind
{
  \title{\Large \bf On regression and leave-one-out adjustment in paired experiments}
  \author{Xinyuan Chen$^{1}$ and Xiangnan Feng$^{2}$\vspace{0.2cm}\\
    $^{1}$Department of Mathematics and Statistics, \\
    Mississippi State University, Mississippi State, MS, USA \\
    xchen@math.msstate.edu\vspace{0.2cm}\\
    $^{2}$Department of Statistics and Data Science, School of Management, \\
    Fudan University, Shanghai, Shanghai, China \\
    fengxiangnan@fudan.edu.cn}
  \date{}
  \maketitle
} \fi

\if0\blind
{
  \bigskip
  \bigskip
  \bigskip
  \begin{center}
    {\Large \bf On regression and leave-one-out adjustment in paired experiments}
\end{center}
  \medskip
} \fi

\begin{abstract}
    In paired experiments, the regression estimator with covariates and pair fixed effects is generally biased, and the leave-one-out estimator removes this bias. We show that the unbiased estimator is not generally better. If the treatment effects have a bounded moment of order higher than two, the mean squared error of the regression estimator is asymptotically at most that of the leave-one-out estimator under mild conditions, and its confidence interval is asymptotically valid and at most as long. The estimators differ mainly in pairs with high leverage. Close matching can create them, because the adjustment then depends mainly on the few poorly matched pairs. The leave-one-out estimator must predict their outcomes from the other pairs, which can greatly increase its variance. It can be better than the regression estimator by a nonvanishing factor only if the effect in some pair deviates from the average effect by at least the order of the square root of the number of pairs. The data do not distinguish such a deviation from a prediction error of the same size, because each pair is observed under one assignment. If such deviations are plausible, our proposed covariate-based rule selects the estimator and gives priority to coverage.
\end{abstract}

\noindent%

\spacingset{1.75} 

\section{Introduction}\label{sec:intro}

In a paired experiment, units with similar baseline covariates are paired, and one unit in each pair is randomly assigned to treatment. This design is common in development economics \citep{BruhnMcKenzie2009} and is also used in education, public health, and online advertising (Section S1 of the Supplementary Material). Covariates may still differ within pairs, and they can be added to the commonly used regression with pair fixed effects \citep{deChaisemartinRamirez2024} to adjust for these differences. We call the coefficient of the treatment indicator in the regression with covariates the regression estimator of the average effect. \citet{Fogarty2018} shows that the regression estimator is consistent, that its usual variance estimator is asymptotically conservative, and that its asymptotic variance is at most that of the difference in means. 

However, the regression estimator is generally biased in finite samples because the outcomes of each pair affect the covariate coefficients used to adjust them. The leave-one-out estimator removes this bias by adjusting each pair with covariate coefficients that are estimated from the other pairs \citep{WuGagnonBartsch2021}. For experiments without pairing, \citet{LeiDing2021} propose a bias correction, and \citet{Abadie2025} develop a leave-one-out estimator that is unbiased and has the same asymptotic variance as the regression-adjusted estimator. Based on these results, the leave-one-out estimator appears to be preferable.

This article shows that the leave-one-out estimator is not generally preferable in paired experiments and that the regression estimator is often the better choice. We compare the two estimators within a design-based framework, where randomization is the only source of uncertainty. Both estimators use the same linear adjustment, so that the comparison isolates the effect of removing the bias. If the treatment effects have a bounded moment of order higher than two and the residual variation of the outcomes does not vanish, the mean squared error of the regression estimator is asymptotically at most that of the leave-one-out estimator, and it can be many times smaller. 

The two estimators differ mainly in pairs with high leverage. The leverage of a pair lies between zero and one and measures the influence of the pair on the estimated coefficients. The regression estimator assigns a low weight to a pair with high leverage, which can lead to bias if the effect in that pair deviates from the average effect. The leave-one-out estimator avoids this bias, but it must predict the outcomes of the pair from the other pairs, which increases its variance. With $n$ pairs, the leave-one-out estimator can be better by a nonvanishing factor only if the effect in some pair deviates from the average effect by at least order $n^{1/2}$. These results allow several pairs to have high leverage, as long as the leverages are bounded away from one.

Pairs with high leverage are relevant in practice because close matching can create them. It makes the covariate differences small in most pairs, and the covariate adjustment then depends mainly on the few pairs that are not well matched. If units are sorted by a normally distributed covariate and adjacent units are paired, the highest leverage does not converge to zero as $n$ increases, and its median is about $0.5$ in our simulations with $n=200$. In the experiment of \citet{GrohMcKenzie2016}, the highest leverage is between $0.31$ and $0.50$ for three of eight outcomes. The conditions of \citet{Fogarty2018} exclude pairs with high leverage because they imply that all leverages converge to zero.

We therefore recommend the regression estimator unless very large effect deviations are plausible. Such a deviation in a pair with high leverage can reduce the coverage of the confidence interval with the usual homoskedastic variance estimator. The data do not reveal this case, because each pair is observed under a single assignment. If it cannot be excluded, we propose a practical rule that gives priority to coverage over the mean squared error and requires only the leverages, which are known before treatment. The rule selects the regression estimator and its confidence interval if a measure of the variation of the leverages is at most one, and the leave-one-out estimator and its confidence interval otherwise. If a single pair has high leverage, the rule selects the regression estimator for a leverage of at most about one half. For a higher leverage, the possible bias is too large relative to the estimated standard error. The rule can be part of a pre-analysis plan.

\section{The two estimators}\label{sec:setup}

Suppose there are $n$ pairs, which can be formed by any method that uses only baseline covariates. Sections S1 and S2.1 of the Supplementary Material discuss such methods and summarize the following notation. Unit $i\in\left\{1,2\right\}$ of pair $j$ has potential outcomes $Y_{ji}\left(1\right)$ and $Y_{ji}\left(0\right)$ under treatment and control and covariates in $\mathbb{R}^p$, all of which are fixed. Let $\varepsilon_j=1$ if unit $1$ of pair $j$ is treated and $\varepsilon_j=-1$ if unit $2$ is treated.

\begin{assumption}\label{ass:design}
    The signs $\varepsilon_1,\ldots,\varepsilon_n$ are independent with $\pr\left(\varepsilon_j=1\right)=\pr\left(\varepsilon_j=-1\right)=1/2$.
\end{assumption}

The effect in pair $j$ is $\theta_j=\sum_{i=1}^2\left\{Y_{ji}\left(1\right)-Y_{ji}\left(0\right)\right\}/2$, and the average effect is $\tau=n^{-1}\sum_{j=1}^n\theta_j$. Let $\delta_j=\left\{Y_{j1}\left(1\right)+Y_{j1}\left(0\right)-Y_{j2}\left(1\right)-Y_{j2}\left(0\right)\right\}/2$ be the average potential outcome of unit $1$ minus the average potential outcome of unit $2$, and let $\ba_j$ be the covariates of unit $1$ minus the covariates of unit $2$. The differences between the treated and the control unit are $\varepsilon_j\ba_j$ in the covariates and
\begin{equation}\label{eq:difference}
    D_j=\theta_j+\varepsilon_j\delta_j
\end{equation}
in the outcomes.

\begin{assumption}\label{ass:rank}
    The $n\times p$ matrix $\bA$ with rows $\ba_1^\top,\ldots,\ba_n^\top$ has full column rank.
\end{assumption}

Let $\widehat{\bm\beta}$ be the slope in the least squares regression of $D_j$ on a constant and $\varepsilon_j\ba_j$ over all pairs, and let $\widehat{\bm\beta}_{\left(j\right)}$ be the slope in the same regression without pair $j$. The regression estimator and the leave-one-out estimator of $\tau$ are
\begin{equation}\label{eq:loo}
    \widehat\tau=\frac1n\sum_{j=1}^n\left(D_j-\varepsilon_j\ba_j^\top\widehat{\bm\beta}\right),\qquad\widetilde\tau=\frac1n\sum_{j=1}^n\left(D_j-\varepsilon_j\ba_j^\top\widehat{\bm\beta}_{\left(j\right)}\right),
\end{equation}
respectively. The regression estimator equals the coefficient of treatment in the unit-level regression with covariates and pair fixed effects. The two estimators differ only in the slope that is used to adjust $D_j$ for the covariate difference $\varepsilon_j\ba_j$. The influence of pair $j$ on this slope is measured by its leverage $h_j=H_{jj}$, where $H_{jl}$ are the elements of $\bH=\bA\left(\bA^\top\bA\right)^{-1}\bA^\top$. The leverages sum to $p$ and do not depend on the assignment. We consider sequences of populations with $n\to\infty$ and fixed $p$, so that only a bounded number of pairs can have a leverage above a given positive constant.

The comparison of the two estimators depends on two unknown quantities of each pair. The effect deviation $d_j=\theta_j-\tau$ is the difference between the effect in pair $j$ and the average effect. The prediction error $e_j$ is the difference between $\delta_j$ and its prediction from the covariates, where the prediction uses the least squares regression of $\delta_l$ on $\ba_l$ over $l\ne j$ without an intercept. Let $\rho_j$ be the residual of pair $j$ in the same regression over all pairs. Then,
\begin{equation}\label{eq:prediction}
    e_j=q_j\rho_j,\qquad q_j=\frac1{1-h_j}.
\end{equation}
The prediction error is at least as large as the residual in absolute value, and the factor $q_j$ increases with the leverage. Let $\bm d$ and $\bm\rho$ be the vectors of $d_j$ and $\rho_j$, and let $\norm{\cdot}$ be the Euclidean norm.

We call the leverage of a pair high if it does not converge to zero. The following proposition shows that high leverage is not restricted to covariates with heavy tails. Only in this proposition, the covariate values are random, and the probability refers to their distribution.

\begin{proposition}\label{prop:sorted}
    Let $p=1$, let the covariate values of the $2n$ units be independent draws from a normal distribution, and let the pairs be formed by sorting the units by the covariate and pairing adjacent units. Then, $1/\max_jh_j=O_{\pr}\left(1\right)$ as $n\to\infty$.
\end{proposition}

Section S3.2 of the Supplementary Material proves Proposition \ref{prop:sorted}. Adjacent units in the center of the distribution are very close to each other, and adjacent units in the tails are farther apart. A few pairs in the tails therefore account for a nonvanishing share of the sum of the squared covariate differences. Even for a normally distributed covariate, close matching can lead to high leverage. In contrast, if the same units are paired at random, the highest leverage converges to zero in probability.

\section{Mean squared error}\label{sec:mse}

The leave-one-out estimator is not well defined if a pair has leverage one, and the following assumption excludes leverages close to one.

\begin{assumption}\label{ass:bounded}
    There is a constant $\kappa>0$ such that $h_j\le1-\kappa$ for all $j$ and $n$.
\end{assumption}

The following theorem shows that the errors $n\left(\widehat\tau-\tau\right)$ and $n\left(\widetilde\tau-\tau\right)$ of the two estimators can be approximated by
\begin{align}
    L&=\sum_{j=1}^n\varepsilon_j\rho_j-\sum_{j=1}^nh_jd_j-\sum_{j\ne l}\varepsilon_j\varepsilon_lH_{jl}d_l,\label{eq:L}\\
    \widetilde L&=\sum_{j=1}^n\varepsilon_je_j-\sum_{j\ne l}\varepsilon_j\varepsilon_lq_jH_{jl}d_l,\label{eq:Ltilde}
\end{align}
respectively. The remainders are of smaller order than $M_n$ with $M_n^2=\sum_{j=1}^n(\rho_j^2+h_jd_j^2)$.

\begin{theorem}\label{thm:mse}
    Suppose Assumptions \ref{ass:design} and \ref{ass:rank} hold and $M_n>0$. Then, $n\left(\widehat\tau-\tau\right)=L+o_{\pr}\left(M_n\right)$ and
    \begin{equation}\label{eq:msereg}
        \E\left(L^2\right)=\sum_{j=1}^n\rho_j^2+\left(\sum_{j=1}^nh_jd_j\right)^2+\sum_{j<l}H_{jl}^2\left(d_j+d_l\right)^2.
    \end{equation}
    If Assumption \ref{ass:bounded} also holds, then $n\left(\widetilde\tau-\tau\right)=\widetilde L+o_{\pr}\left(M_n\right)$ and
    \begin{equation}\label{eq:mseloo}
        \E\left(\widetilde L^2\right)=\sum_{j=1}^ne_j^2+\sum_{j<l}H_{jl}^2\left(q_jd_l+q_ld_j\right)^2.
    \end{equation}
\end{theorem}

Section S3.3 of the Supplementary Material proves Theorem \ref{thm:mse}. We call $\E(L^2)/n^2$ and $\E(\widetilde L^2)/n^2$ the asymptotic mean squared errors of $\widehat\tau$ and $\widetilde\tau$, respectively. Averaged over the assignments, the regression estimator gives pair $j$ a weight approximately proportional to $1-h_j$. This weighting leads to estimation bias if the effects of pairs with high leverage deviate from the average effect, and the second term in \eqref{eq:msereg} is the squared bias. The leave-one-out estimator gives all pairs the same weight, and \eqref{eq:mseloo} has no such term. However, \eqref{eq:mseloo} contains the squared prediction errors in place of the squared residuals in \eqref{eq:msereg}, and $e_j^2\ge\rho_j^2$ for every pair.

The squared bias is of smaller order than $\norm{\bm\rho}^2$ under the following assumption, which leads to our main result on the mean squared error.

\begin{assumption}\label{ass:moderate}
    For every $n$, $\norm{\bm\rho}>0$. As $n\to\infty$, $\max_j\left|d_j\right|=o\left(\norm{\bm\rho}\right)$.
\end{assumption}

\begin{corollary}\label{cor:bound}
    Suppose Assumptions \ref{ass:design} and \ref{ass:rank} hold, $h_j<1$ for all $j$, and $\norm{\bm\rho}>0$. Then,
    \begin{equation}\label{eq:bound}
        \frac{\E(L^2)}{\E(\widetilde L^2)}\le1+p\left(p+2\right)\frac{\max_jd_j^2}{\norm{\bm\rho}^2}.
    \end{equation}
    If Assumption \ref{ass:moderate} also holds, the limit superior of this ratio is at most one.
\end{corollary}

Section S3.4 of the Supplementary Material proves Corollary \ref{cor:bound}. Commonly used conditions imply Assumption \ref{ass:moderate} if $\norm{\bm\rho}^2/n$ is bounded away from zero. It then holds if the effects have a bounded moment of order higher than two, whereas \citet{Fogarty2018} assumes bounded fourth moments of the effects. If the effects are independent draws from a distribution, a finite variance is sufficient. Under Assumptions \ref{ass:bounded} and \ref{ass:moderate}, the removal of the bias therefore does not lead to a smaller mean squared error in the limit, even if several pairs have high leverage. The leave-one-out estimator can be better by a nonvanishing factor only if some effect deviation is at least of order $\norm{\bm\rho}$, which is typically of order $n^{1/2}$. We call effect deviations of at least this order very large.

In contrast, under Assumptions \ref{ass:bounded} and \ref{ass:moderate}, the mean squared error of the leave-one-out estimator is larger by a nonvanishing factor if a pair with high leverage has a prediction error of order $\norm{\bm\rho}$. Such an error can arise from a nonlinear relation between the outcomes and the covariates, because the prediction extrapolates from pairs with much smaller covariate differences. Section S3.5 of the Supplementary Material quantifies the comparison for a single pair with high leverage.

\section{Information in the data}\label{sec:data}

By Corollary \ref{cor:bound}, the leave-one-out estimator can be better by a nonvanishing factor only if some effect deviation is very large, whereas a large prediction error in a pair with high leverage favors the regression estimator. It therefore seems natural to use the observed outcomes to determine which case holds. However, this section shows that the outcomes do not distinguish them.

For a given population, consider a pair $j$ and a constant $m>0$. Let $\mathcal{E}_+$ and $\mathcal{E}_-$ be the populations in which $\pm m/2$ is added to both treated outcomes of pair $j$ and subtracted from both control outcomes, so that the effect $\theta_j$ changes by $\pm m$. Let $\mathcal{O}_+$ and $\mathcal{O}_-$ be the populations in which $\pm m/2$ is added to both potential outcomes of unit $1$ and subtracted from those of unit $2$, so that $\delta_j$ and the prediction error $e_j$ change by $\pm m$. By \eqref{eq:difference}, $D_j$ changes by $\pm m$ in $\mathcal{E}_\pm$ and by $\pm\varepsilon_jm$ in $\mathcal{O}_\pm$, and only one value of $\varepsilon_j$ is observed.

\begin{theorem}\label{thm:data}
    Suppose Assumption \ref{ass:design} holds. For every function $\varphi$ of the assignment and the observed outcomes with values in $\left[0,1\right]$, $\E_{\mathcal{E}_+}\left(\varphi\right)+\E_{\mathcal{E}_-}\left(\varphi\right)=\E_{\mathcal{O}_+}\left(\varphi\right)+\E_{\mathcal{O}_-}\left(\varphi\right)$.
\end{theorem}

Section S3.6 of the Supplementary Material proves Theorem \ref{thm:data} and extends it to simultaneous changes in any number of pairs, where both sides are sums over all combinations of the signs of the changes. Theorem \ref{thm:data} and this extension imply that the observed outcomes cannot in general determine which estimator is better, regardless of the number of pairs with high leverage. For example, let $\varphi=1$ if a procedure based on the outcomes selects the leave-one-out estimator, and let $\varphi=0$ otherwise. Averaged over the changes $m$ and $-m$, the probability of this selection is then the same for a change in the effect and for a change in the prediction error. A procedure that often selects the leave-one-out estimator for very large effect deviations therefore also often selects it for equally large prediction errors, although these errors favor the regression estimator. For this reason, we develop an estimator selection rule that uses only the covariates.

\section{Confidence intervals and a rule for the choice}\label{sec:intervals}

Let $\widehat V$ be the usual homoskedastic variance estimator of $\widehat\tau$ in the regression with covariates and pair fixed effects. The variance estimator $\widetilde V$ of $\widetilde\tau$ multiplies the residual of each pair $j$ in $\widehat V$ by $q_j$. Let $z_\alpha$ be the $1-\alpha/2$ quantile of the standard normal distribution. We call the conventional interval $\widehat\tau\pm z_\alpha\widehat V^{1/2}$ the regression interval and $\widetilde\tau\pm z_\alpha\widetilde V^{1/2}$ the leave-one-out interval. The leave-one-out interval is at least as long as the regression interval, because $q_j\ge1$. An interval is asymptotically valid if the limit inferior of the probability that it contains $\tau$ is at least $1-\alpha$. Our main result on confidence intervals uses Assumption \ref{ass:moderate} and the following assumption on the residuals, which allows one large residual. The usual Lindeberg condition, in contrast, allows none.

\begin{assumption}\label{ass:one}
    There are pairs $j_n$ such that $\max_{j\ne j_n}\left|\rho_j\right|=o\left(\norm{\bm\rho}\right)$.
\end{assumption}

\begin{theorem}\label{thm:outcome}
    Suppose Assumptions \ref{ass:design}, \ref{ass:rank}, \ref{ass:moderate} and \ref{ass:one} hold, and $z_\alpha^2\ge3$. Then, the regression interval is asymptotically valid. If Assumption \ref{ass:bounded} also holds, the leave-one-out interval is asymptotically valid.
\end{theorem}

Section S3.7 of the Supplementary Material proves Theorem \ref{thm:outcome}. The regression interval is valid for any leverages, because the bias of the regression estimator is of smaller order than its standard error under Assumption \ref{ass:moderate}. Since the regression interval is also at most as long as the leave-one-out interval, the regression estimator is preferable for estimation and for inference under Assumptions \ref{ass:moderate} and \ref{ass:one}. Assumption \ref{ass:moderate} excludes only very large effect deviations. The condition $z_\alpha^2\ge3$, which allows for a nonnormal limit distribution, holds for $95\%$ and $99\%$ intervals.

We now consider effect deviations that can be very large. The bias of the regression estimator can then be of the same order as its standard error. Let $\overline q$ be the mean of $q_1,\ldots,q_n$ and
\begin{equation}\label{eq:Gamma}
    \Gamma=\frac{n-p}n\left\{\sum_{j=1}^n\left(q_j-\overline q\right)^2\right\}^{1/2},
\end{equation}
which measures the variation of the leverages and is zero if all leverages are equal. Let $\rmax=\max_{j\ne l}\left|H_{jl}\right|\left(q_jq_l\right)^{1/2}$, which is the largest absolute correlation between the residuals of a homoskedastic regression on $\ba_1,\ldots,\ba_n$.

\begin{assumption}\label{ass:uncorrelated}
    As $n\to\infty$, $\rmax\to0$.
\end{assumption}

\begin{assumption}\label{ass:nodominant}
    For every $n$, $\norm{\bm\rho}^2+\norm{\bm d}^2>0$. As $n\to\infty$, $\max_j\rho_j^2=o\left(\norm{\bm\rho}^2+\norm{\bm d}^2\right)$.
\end{assumption}

\begin{theorem}\label{thm:effect}
    Suppose Assumptions \ref{ass:design}--\ref{ass:bounded}, \ref{ass:uncorrelated} and \ref{ass:nodominant} hold. Then, the leave-one-out interval is asymptotically valid. If $\limsup_{n\to\infty}\Gamma\le1$ and $z_\alpha^2\ge3$, the regression interval is asymptotically valid.
\end{theorem}

Section S3.8 of the Supplementary Material proves Theorem \ref{thm:effect}. This theorem allows arbitrarily large effect deviations. Section S2.2 of the Supplementary Material shows that the conditions of \citet{Fogarty2018} imply Assumptions \ref{ass:bounded}--\ref{ass:nodominant} for large $n$ if $\norm{\bm\rho}^2/n$ is bounded away from zero, and it discusses when each assumption fails. Effect deviations can increase the bias of the regression estimator, but they also increase $\widehat V$. The ratio of the absolute bias to $\widehat V^{1/2}$ is asymptotically at most $\Gamma$, and the larger $\widehat V$ compensates for the bias if $\Gamma\le1$. Since $\Gamma$ depends only on the covariates, we propose the following rule for the choice between the two estimators. The rule selects the regression estimator and its interval if $\Gamma\le1$, and it selects the leave-one-out estimator and its interval if $\Gamma>1$.

\begin{corollary}\label{cor:rule}
    Suppose Assumptions \ref{ass:design}--\ref{ass:bounded} hold and $z_\alpha^2\ge3$. Suppose also that either Assumptions \ref{ass:moderate} and \ref{ass:one} or Assumptions \ref{ass:uncorrelated} and \ref{ass:nodominant} hold. Then, the interval selected by the rule is asymptotically valid. If $h_1=h>1/2$ is fixed and $\max_{j\ge2}h_j\to0$, there are populations that satisfy Assumptions \ref{ass:uncorrelated} and \ref{ass:nodominant} for which the coverage of the regression interval has a limit below $1-\alpha$.
\end{corollary}

Section S3.9 of the Supplementary Material proves Corollary \ref{cor:rule}. Assumption \ref{ass:uncorrelated} holds under Assumption \ref{ass:bounded} if at most one pair has high leverage. If this leverage is $h$, $\Gamma$ converges to $h/\left(1-h\right)$, and $\Gamma\le1$ corresponds to $h\le1/2$. If a single pair has high leverage, the rule therefore protects the coverage under Assumption \ref{ass:nodominant}, which allows a very large effect deviation. If pairs in both tails have high leverage, as in the setting of Proposition \ref{prop:sorted}, Assumption \ref{ass:uncorrelated} does not hold, and the corollary requires Assumptions \ref{ass:moderate} and \ref{ass:one}.

\section{Numerical results}\label{sec:numerical}

\subsection{Simulation}\label{sec:simulation}

This study compares the two estimators and their intervals in two designs with $n=200$ pairs and one covariate. In the sorted design, the covariate has a standard normal distribution or a Pareto distribution with index $1.5$, the units are sorted by the covariate, and adjacent units are paired. The control outcome is the sum of the covariate and an error, which is the product of a standard normal draw and the absolute value of the covariate. The effects are bounded and range from $0$ to $2$ across the pairs, or they are linear in the pair mean of the covariate with slope $1/2$. In the single-pair design, one pair has leverage $0.3$ or $0.7$, and either its effect deviation or its prediction error is about $2n^{1/2}$ times the standard deviation of $\delta_j$ in the other pairs. We draw $1000$ populations and $2000$ assignments per population for each setting. Table \ref{tab:random} reports the highest leverage, the ratio of the root mean squared error of the leave-one-out estimator to that of the regression estimator, and the coverage and relative lengths of the intervals. The column Rule refers to the interval selected by the rule.

\begin{table}[!ht]
    \caption{Results for $200$ pairs formed by sorting and for a single pair with high leverage. The coverage is the average over the populations, with Monte Carlo standard errors below $1$ percentage point, and the other columns are medians. The lengths are relative to the regression interval.}
    \centering
    \setlength{\tabcolsep}{3.4pt}
    \begin{tabular}{@{}llccccccc@{}}
        \toprule
        & & Highest & & \multicolumn{3}{c}{Coverage (\%)} & \multicolumn{2}{c}{Relative length}\\
        \cmidrule(lr){5-7}\cmidrule(lr){8-9}
        Design & Setting & leverage & Ratio & Regression & \hd{Leave-}{one-out} & Rule & \hd{Leave-}{one-out} & Rule\\
        \midrule
        Sorted, normal & Bounded effects & 0.50 & 1.02 & 96.5 & 96.6 & 96.6 & 1.02 & 1.01\\
        & Linear effects & 0.50 & 1.02 & 96.1 & 96.2 & 96.2 & 1.02 & 1.01\\
        Sorted, Pareto & Bounded effects & 0.93 & 1.57 & 95.7 & 97.6 & 97.6 & 1.57 & 1.57\\
        & Linear effects & 0.93 & 1.63 & 88.5 & 96.2 & 96.1 & 1.65 & 1.65\\
        Single pair & Effect deviation & 0.30 & 0.92 & 99.1 & 99.9 & 99.1 & 1.24 & 1.00\\
        & Effect deviation & 0.70 & 0.70 & 86.8 & 99.9 & 99.9 & 1.63 & 1.63\\
        & Prediction error & 0.30 & 1.24 & 96.2 & 97.7 & 96.2 & 1.24 & 1.00\\
        & Prediction error & 0.70 & 1.63 & 94.9 & 97.6 & 97.6 & 1.63 & 1.63\\
        \bottomrule
    \end{tabular}
    \label{tab:random}
\end{table}

The results match Proposition \ref{prop:sorted}, Corollary \ref{cor:bound}, Theorem \ref{thm:outcome}, and Corollary \ref{cor:rule}. In the sorted design, the leave-one-out estimator usually has the larger root mean squared error, especially with Pareto covariates. With bounded effects, the regression interval has coverage above the nominal level and is shorter than the leave-one-out interval. With Pareto covariates and linear effects, some effect deviations are very large, and the regression interval has coverage below the nominal level. The rule uses only the covariates and selects the leave-one-out estimator in most populations with Pareto covariates, even if the effects are bounded. It is therefore intended for settings in which very large effect deviations are plausible. In the single-pair design, the rule selects the regression interval for the lower leverage, which has coverage above the nominal level and is shorter than the leave-one-out interval. For the higher leverage, the regression interval has coverage below the nominal level if the effect deviation is very large, and the rule selects the leave-one-out interval. Section S4 of the Supplementary Material shows that the two estimators have similar root mean squared errors with normal covariates and homoskedastic errors, and that all three intervals can have coverage below the nominal level.

\subsection{An experiment with small firms}\label{sec:egypt}

This study applies the two estimators to the experiment of \citet{GrohMcKenzie2016}, who randomize an insurance offer to owners of small firms in Egypt within matched pairs. We use the data of \citet{BaiHsiehLiuTabordMeehan2024}. The outcomes are the monthly profits, the monthly revenue, and the number of paid employees of the firm, which are three of eight outcomes for which a leverage exceeds $0.1$. The covariates are the baseline value of the outcome and, for profits and revenue, an indicator for a missing baseline value. The pair with the largest baseline value has the highest leverage. Table \ref{tab:egypt} reports the results.

\begin{table}[!ht]
    \caption{Estimates and $95\%$ intervals for the experiment in Egypt. The value of $\Gamma$ is based on all pairs with available covariates, and the other columns are based on the pairs with observed outcomes. The difference is $\left|\widetilde\tau-\widehat\tau\right|/\widehat V^{1/2}$. Profits and revenue are capped monthly averages in Egyptian pounds.}
    \centering
    \setlength{\tabcolsep}{2.7pt}
    \begin{tabular}{@{}lcccccccc@{}}
        \toprule
        & & & & \multicolumn{2}{c}{Regression} & \multicolumn{2}{c}{Leave-one-out} & \\
        \cmidrule(lr){5-6}\cmidrule(lr){7-8}
        Outcome & $n$ & $\max_jh_j$ & $\Gamma$ & Estimate & Interval & Estimate & Interval & Difference\\
        \midrule
        Profits & 1403 & 0.50 & 0.97 & $-55$ & $(-146,35)$ & $-50$ & $(-143,42)$ & 0.11\\
        Revenue & 1401 & 0.31 & 0.46 & $-714$ & $(-1275,-154)$ & $-700$ & $(-1267,-133)$ & 0.05\\
        Paid employees & 1404 & 0.33 & 0.48 & $-0.01$ & $(-0.10,0.08)$ & $-0.01$ & $(-0.10,0.09)$ & 0.10\\
        \bottomrule
    \end{tabular}
    \label{tab:egypt}
\end{table}

Since the rule is applied before treatment, we compute $\Gamma$ from all pairs with available covariates. The rule selects the regression estimator for all three outcomes. For profits, $\Gamma$ is $0.97$, and it is $1.002$ among the pairs with observed outcomes. The bias of the regression estimator for profits is at most about one quarter of its standard error, because profits are capped. Both intervals exclude zero for revenue and contain zero for profits and paid employees. Section S5 of the Supplementary Material derives the bound on the bias and reports additional results.

\section{Discussion}\label{sec:discussion}

Unbiasedness is not a sufficient reason to prefer the leave-one-out estimator in paired experiments. Close matching can create pairs with high leverage, which can greatly increase the variance of the leave-one-out estimator. We recommend the regression estimator and its interval if the largest plausible effect deviation is small relative to $n$ times the anticipated standard error, for example, because the outcome is bounded. Otherwise, we recommend the rule based on $\Gamma$, which protects the coverage if a single pair has high leverage and all prediction errors are small.

Outcomes that are measured repeatedly before treatment can provide information on the prediction errors. Methods that use such measurements for the choice are left for future work.

\section*{Supplementary Material}
\label{SM}

The Supplementary Material includes the proofs and additional numerical results.

\bibliographystyle{jasa3}
\bibliography{paired_experiments_refs}

@misc{Abadie2025,
  author       = {Abadie, Alberto and Ghadiri, Mehrdad and Jadbabaie, Ali and JafariNodeh, Mahyar},
  title        = {Unbiased regression-adjusted estimation of average treatment effects in randomized controlled trials},
  year         = {2026},
  howpublished = {arXiv:2511.03236v2}
}

@article{BaiHsiehLiuTabordMeehan2024,
  author  = {Bai, Yuehao and Hsieh, Meng Hsuan and Liu, Jizhou and Tabord-Meehan, Max},
  title   = {Revisiting the analysis of matched-pair and stratified experiments in the presence of attrition},
  journal = {J. Appl. Econom.},
  year    = {2024},
  volume  = {39},
  pages   = {256--268}
}

@article{deChaisemartinRamirez2024,
  author  = {{de Chaisemartin}, Cl{\'e}ment and Ramirez-Cuellar, Jaime},
  title   = {At what level should one cluster standard errors in paired and small-strata experiments?},
  journal = {Am. Econ. J. Appl. Econ.},
  year    = {2024},
  volume  = {16},
  pages   = {193--212}
}

@article{Fogarty2018,
  author  = {Fogarty, Colin B.},
  title   = {Regression-assisted inference for the average treatment effect in paired experiments},
  journal = {Biometrika},
  year    = {2018},
  volume  = {105},
  pages   = {994--1000}
}

@article{GrohMcKenzie2016,
  author  = {Groh, Matthew and McKenzie, David},
  title   = {Macroinsurance for microenterprises: {A} randomized experiment in post-revolution {Egypt}},
  journal = {J. Dev. Econ.},
  year    = {2016},
  volume  = {118},
  pages   = {13--25}
}

@article{WuGagnonBartsch2021,
  author  = {Wu, Edward and Gagnon-Bartsch, Johann A.},
  title   = {Design-based covariate adjustments in paired experiments},
  journal = {J. Educ. Behav. Stat.},
  year    = {2021},
  volume  = {46},
  pages   = {109--132}
}

@article{LeiDing2021,
  author  = {Lei, Lihua and Ding, Peng},
  title   = {Regression adjustment in completely randomized experiments with a diverging number of covariates},
  journal = {Biometrika},
  year    = {2021},
  volume  = {108},
  pages   = {815--828}
}

@article{BruhnMcKenzie2009,
  author  = {Bruhn, Miriam and McKenzie, David},
  title   = {In pursuit of balance: {Randomization} in practice in development field experiments},
  journal = {Am. Econ. J. Appl. Econ.},
  year    = {2009},
  volume  = {1},
  pages   = {200--232}
}

\end{document}